# CrossWave enables reduced-sensing microscopy through cross-wavelength knowledge distillation

*Jiarui Xie[1], Andreas Wallucks[2], Lan Anh Huynh[2], Manuel Sage[1], Nicolas Leo Graf[2], Yifan Wang[1], Thomas Duchaine[3], David Juncker[2]* & Yaoyao Fiona Zhao[1]**

[1] Department of Mechanical Engineering, McGill University, Montreal, Quebec, Canada
[2] Department of Biomedical Engineering, McGill University, Montreal, Quebec, Canada
[3] Department of Biochemistry, McGill University, Montreal, Quebec, Canada

*Correspondence: David Juncker (david.juncker@mcgill.ca) and Yaoyao Fiona Zhao (yaoyao.zhao@mcgill.ca)

## Abstract

Multispectral microscopy provides complementary views of a specimen, but spectral channels often contain substantial redundancy. Acquiring and processing multiple spectral observations also increases optical complexity, measurement time, and operator intervention. Here we introduce CrossWave, a cross-wavelength knowledge-distillation framework that learns from shared information across multi-wavelength measurements and transfers knowledge from auxiliary wavelengths to a model operating with fewer spectral measurements at inference, a setting we refer to as reduced-sensing microscopy. Using prediction- and feature-level distillation, CrossWave calibrates the reduced-wavelength representation toward that learned from the richer observations. In interferometric scattering microscopy, different wavelength channels contain strongly overlapping size-related information while exhibiting wavelength-dependent observability. Multi-wavelength imaging of lipid nanoparticles consequently improved size-proxy estimation, and CrossWave transferred most of this advantage to single-wavelength models, with a 555 nm student recovering 83% of the fusion improvement in mean absolute error while requiring only fixed-wavelength acquisition at deployment. We further demonstrated the same principle in breast-tissue virtual staining, where multispectral autofluorescence supervision improved virtual H&E generation from DAPI alone while preserving tissue morphology. CrossWave therefore converts spectral redundancy into training-time supervision, reducing spectral complexity at deployment. More broadly, these results suggest that CrossWave may provide a general strategy for multispectral microscopy when optical measurements share substantial information but express it with different observability, allowing richer multi-wavelength observations to guide a model toward information that is present, but difficult to learn, from the reduced measurement alone.

## Introduction

Optical microscopy increasingly exploits measurements acquired across multiple wavelengths to reveal information that is difficult to access from a single spectral observation[1]. Because light-matter interactions vary with wavelength, different spectral bands can emphasize different structural, chemical, or molecular characteristics of the same specimen, and integrating these observations can improve downstream computational inference[2]. Multispectral and hyperspectral microscopy have accordingly been applied to tasks ranging from cellular characterization and tissue analysis to virtual staining and pathological diagnosis[3-5]. Recent computational microscopy systems increasingly combine optical design with machine learning (ML)-based processing to exploit such wavelength-dependent information, further demonstrating the value of spectrally resolved measurements for revealing structural, molecular, and physical properties of specimens[6,7].

The information gained from richer spectral sensing, however, comes with increased acquisition overhead and system complexity. Increasing the number of measured wavelengths may require additional or tunable illumination sources, spectral filters, wavelength switching, repeated measurements, and registration across observations, while also increasing data volume and processing requirements[8]. These constraints become particularly important during system deployment, where imaging speed, system cost, and operator intervention are key practical considerations. Computational approaches have therefore increasingly sought to reduce measurement requirements. Learned denoising, for example, can enable shorter integration times and faster hyperspectral acquisition[9]. Simplified optical systems are also particularly valuable in settings where affordability, robustness, and ease of operation constrain deployment[10]. The resulting challenge is therefore not only how to extract more information from richer measurements, but also how much of that sensing complexity must remain present when a trained computational system is deployed.

One opportunity arises from the substantial redundancy that exists across spectral measurements. Hyperspectral data commonly exhibit strong inter-band correlations and can often be represented in lower-dimensional spectral spaces, an observation that underlies band selection, sparse sampling, compressive acquisition, and computational reconstruction strategies[11]. In microscopy specifically, sparse spectral sampling has shown that only a small subset of Raman frequencies may be required to preserve task-discriminative information, substantially reducing spectral acquisition while maintaining downstream performance[12]. Microscopy hyperspectral studies similarly report that only subsets of measured bands may contribute strongly to a given classification task[3]. Yet redundancy does not imply that wavelength channels are equivalent. Optical responses remain wavelength-dependent: multi-wavelength scattering measurements can exhibit notably different discriminatory power for the same underlying cellular property[4], while information that is degraded or weakly represented in one spectral band can remain more readily accessible in correlated bands[13]. Existing spectral-reduction approaches generally exploit these properties by selecting informative bands, compressing measurements, or reconstructing omitted spectral information. For example, heterospectral compensation uses correlations between bands to recover missing spatial-spectral details[13], whereas computational multiplexing methods, such as extensible immunofluorescence, use acquired channels to predict experimentally unmeasured ones[14]. These approaches reduce physical acquisition, but they typically do so by deciding which measurements to retain or by computationally reconstructing measurements that were not acquired.

A parallel body of work suggests another possibility: richer measurements available during training can improve representations that later operate with reduced inputs. Cross-modal representation learning can extract shared task-relevant structure from paired observations without explicitly translating one modality into another; CoMIR, for example, learned a common representation for multimodal image registration and demonstrated advantages over explicit image-to-image translation for the downstream task[15]. Knowledge distillation extends this principle by allowing a model trained with richer information to supervise a model that no longer receives all of those inputs at inference. Multimodal-to-unimodal distillation has been used to transfer privileged information from multimodal teachers to reduced-modality students in medical diagnosis and other sensing problems[16,17]. However, these studies predominantly address heterogeneous or complementary modalities whose absence is treated as a missing-modality problem. Comparatively less explored is whether redundancy among physically coupled wavelength observations within the same microscopy modality can itself be converted into transferable supervision, such that wavelengths removed from deployment can first be used to improve the representations learned from the wavelength that remains.

We therefore consider three related hypotheses. First, the **redundancy hypothesis** proposes that different wavelength bands contain substantial overlapping information about the same underlying specimen state, such that individual bands retain sufficient information for the target inference task. Second, the **differential-observability hypothesis** proposes that this shared information is not expressed equivalently across wavelengths: wavelength-dependent optical interactions can make a feature clearly expressed in one band but only weakly manifested in another. Third, the **transferability hypothesis** proposes that these relationships create an opportunity for cross-wavelength knowledge transfer. Optical cues that are clearly expressed in one wavelength may provide supervision that helps a model recognize a subtler manifestation of the same optical cues in another wavelength. More generally, an optical cue that is clearly expressed in one wavelength may not be directly observable in another, but may still be statistically associated with features present there, creating an opportunity for cross-wavelength learning to exploit these relationships. In both cases, representations learned from richer multi-wavelength observations may help calibrate a single-wavelength representation toward information that would otherwise be difficult to learn from that wavelength alone.

Here we introduce CrossWave, a redundancy-aware cross-wavelength knowledge-distillation framework for reduced-sensing microscopy. We define reduced-sensing microscopy as inference performed with a reduced spectral acquisition configuration relative to the richer multi-wavelength measurements available during training. During training, a teacher learns from registered multi-wavelength measurements, whereas a student receives only the wavelength configuration intended for deployment. CrossWave combines target supervision with prediction- and feature-level distillation to transfer information learned from the richer wavelength observations into the reduced-sensing representations. When the same information is present across wavelengths but expressed more subtly in the retained wavelength, teacher supervision can help the student recognize these weaker manifestations. When information from omitted wavelengths is instead predictable from correlated features in the retained measurement, CrossWave can learn and exploit these cross-wavelength relationships. The auxiliary wavelengths are therefore required only during training and can be omitted at inference. In contrast to conventional multimodal fusion, which retains the richer sensing configuration, and spectral reconstruction, which attempts to computationally reproduce omitted measurements, CrossWave directly optimizes the retained sensing configuration for the downstream inference task.

We first investigate CrossWave using wavelength-resolved interferometric scattering microscopy (iSCAT) for lipid nanoparticle (LNP) size photometry. Measurements of the same particle at different wavelengths provide a physically interpretable setting for examining redundancy, differential observability, and cross-wavelength transfer. We test whether individual wavelength observations contain overlapping size-related information, whether wavelength-dependent interferometric imaging physics produces distinct optical manifestations of that information, and whether a reduced-wavelength student can recover part of the performance advantage of multi-wavelength sensing through knowledge distillation. We further examine latent representations and spatial model responses to determine whether knowledge distillation alters how the reduced-wavelength model encodes particle information. Finally, we evaluate the same principle in a structurally distinct microscopy problem, virtual staining of breast tissue from autofluorescence images, extending CrossWave from nanoscale scalar inference to microscale image-to-image translation. Together, these studies examine CrossWave across both physically coupled and statistically correlated cross-wavelength settings, establishing a learning strategy in which spectral complexity can be concentrated during training rather than retained in the deployed imaging system.

# Results

## CrossWave distills multi-wavelength information to reduced-wavelength inference

CrossWave was designed to transfer information learned from richer multi-wavelength measurements to a model operating with reduced spectral sensing. The framework follows a teacher-student architecture in which the teacher receives registered observations acquired at multiple wavelengths, whereas the student receives only the wavelength configuration intended for deployment (Fig. 1a). During training, both models are optimized for the same downstream prediction target, while the student additionally learns from the teacher through prediction-level and feature-level distillation. The auxiliary wavelength measurements therefore provide privileged supervision during training but are not required during inference.

We first demonstrated CrossWave using wavelength-resolved iSCAT for LNP size photometry. iSCAT detects nanoparticles through interference between light scattered by the particle and a reference reflection from the glass-sample interface. Because the scattered field depends on particle properties including size and refractive-index contrast, the resulting interferometric signal contains size-related information that can be used for label-free size photometry. In our experiments, individual nanoparticles were imaged at 440, 555, and 740 nm, providing three registered wavelength-resolved observations of the same particle (Fig. 1a). Fluorescence intensity measured from Cy3-labelled particles was used to define the prediction target. Because fluorescence intensity scales approximately with particle volume under the experimental conditions[18], its cube root was used as a size-related proxy,

$$y = \sqrt[3]{I_{\mathrm{Cy3}}}, \tag{1}$$

where $I_{\mathrm{Cy3}}$ denotes the measured Cy3 fluorescence intensity.

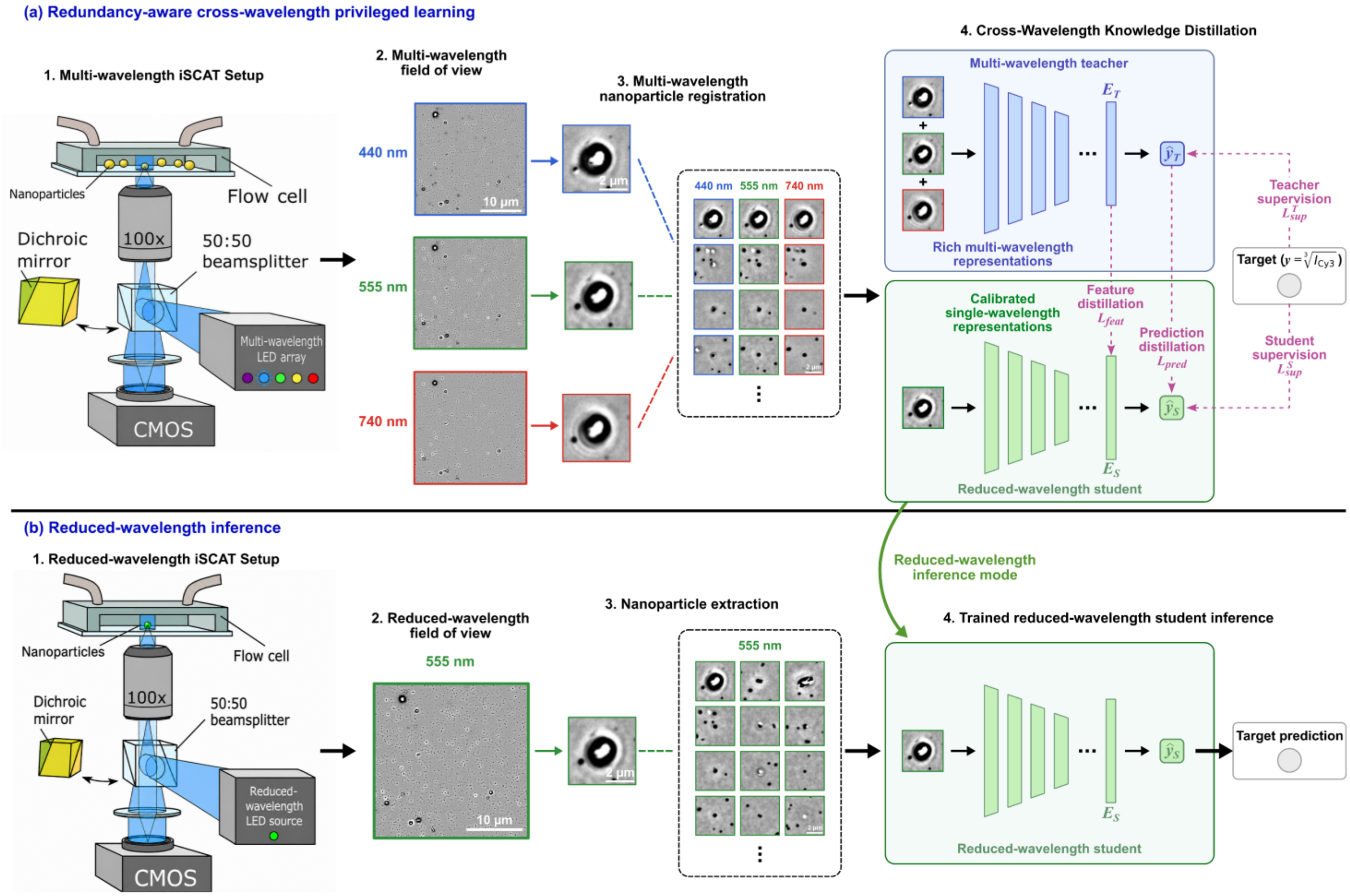

**Fig. 1 | CrossWave framework for redundancy-aware cross-wavelength privileged learning and reduced-wavelength inference.** **a**, During training, nanoparticles are imaged by multi-wavelength interferometric scattering (iSCAT) microscopy at 440, 555, and 740 nm. Wavelength-resolved fields of view are used to extract and register corresponding observations of the same nanoparticles across wavelengths. The registered multi-wavelength measurements are provided to a multi-wavelength teacher, whereas the student receives only the retained wavelength. CrossWave transfers information from the teacher to the student through feature distillation, $L_{\text{feat}}$, and prediction distillation, $L_{\text{pred}}$, while both networks are supervised by the target $y$ through $L_{\text{sup}}$. Here, $y = \sqrt[3]{I_{Cy3}}$ denotes the cube-root Cy3 intensity, used as a size proxy. **b**, At inference, only the retained wavelength is acquired. Nanoparticles are extracted from the reduced-wavelength field of view and processed by the trained student to predict the size proxy without requiring the teacher or auxiliary wavelengths.

The multi-wavelength teacher was trained using the combined 440, 555, and 740 nm observations, whereas separate reduced-sensing CrossWave students were trained using individual wavelength bands. The student objective combined direct supervision from the measured size proxy with knowledge transferred from the teacher. Specifically, the total loss incorporated a supervised prediction loss ($L_{\text{sup}}$), a prediction-distillation loss ($L_{\text{pred}}$) that encouraged agreement between teacher and student outputs, and a feature-distillation loss ($L_{\text{feat}}$) that aligned intermediate representations (Fig. 1). This design allows the student to retain direct supervision from experimental measurements while simultaneously learning from the richer representation available to the multi-wavelength teacher. At inference, only the trained student model and its corresponding retained wavelength are required (Fig. 1b). The multi-wavelength teacher and auxiliary wavelength measurements are removed from the deployment pipeline.

## Wavelength-dependent optical signature

The same nanoparticles exhibited visibly different optical signatures when imaged at 440, 555, and 740 nm (Fig. 2a). These differences became more pronounced across particle sizes. While all three wavelength channels observed the same underlying particles, their apparent spatial profiles and contrast varied with wavelength, indicating that particle-related information was not expressed identically across the spectral bands.

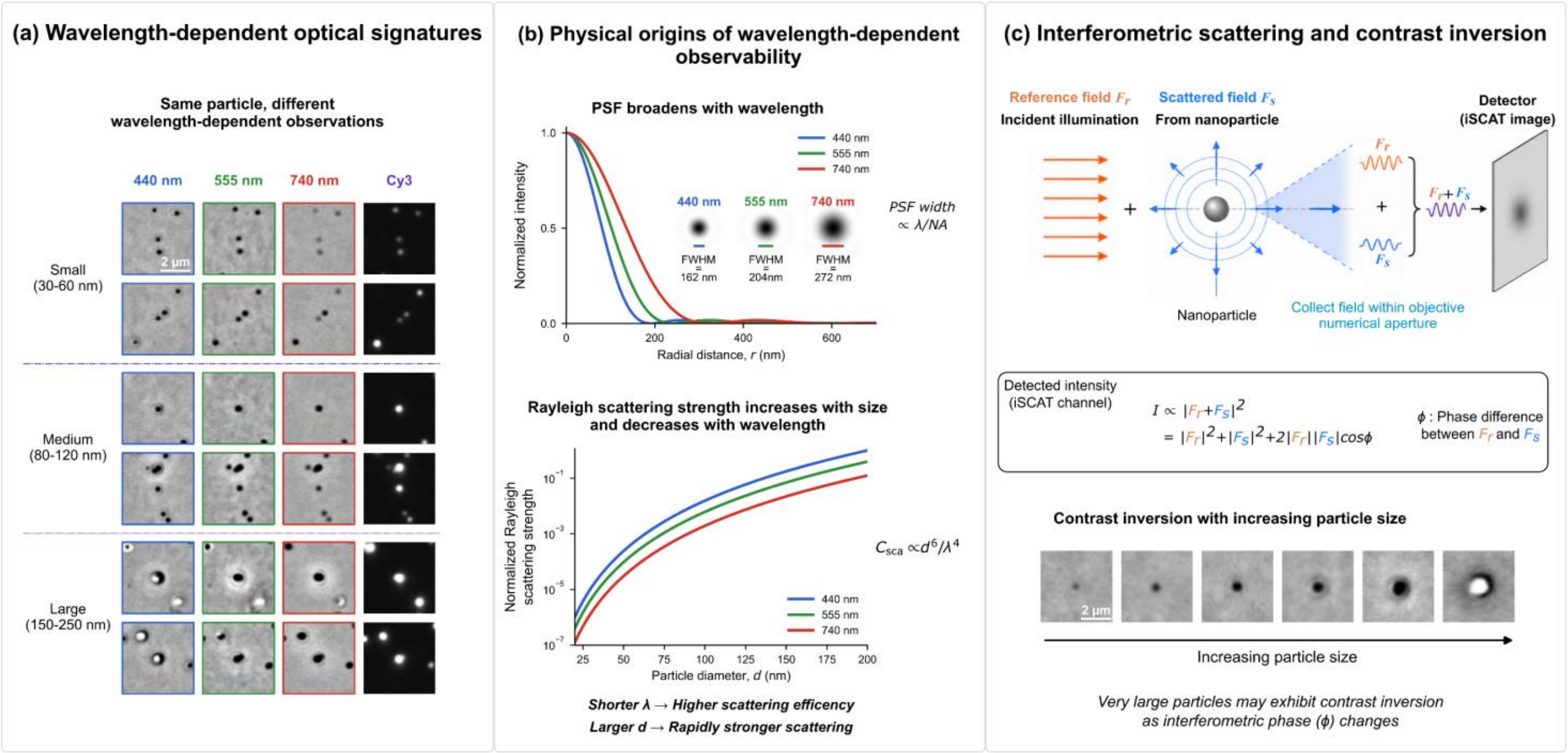

**Fig. 2 | Wavelength-dependent optical signatures and interferometric contrast of nanoparticles in iSCAT imaging.** **a**, Representative observations of the same nanoparticles acquired at 440, 555, and 740 nm, together with the corresponding Cy3 fluorescence signal, illustrating wavelength-dependent differences in particle appearance across representative size ranges. **b**, Physical factors contributing to wavelength-dependent observability. Top, diffraction-limited point-spread functions broaden with increasing wavelength. Bottom, the relative Rayleigh scattering strength increases strongly with particle diameter and decreases with wavelength, following $C_{sca} \propto d^6/\lambda^4$ under the Rayleigh approximation. **c**, Interferometric scattering and size-dependent contrast inversion in iSCAT. The detected signal arises from interference between the reference field $F_r$ and the nanoparticle-scattered field $F_s$, such that $I \propto | F_r + F_s |^2 = | F_r |^2 + | F_s |^2 + 2 | F_r || F_s | \cos \phi$, where $\phi$ is their phase difference. Representative observations show the evolution of iSCAT contrast with increasing particle size, including contrast inversion at larger sizes as the interferometric phase changes.

Several wavelength-dependent factors can influence nanoparticle appearance in iSCAT. Here, we focus on two major effects: diffraction-limited spatial resolution and wavelength-dependent scattering strength. First, the diffraction-limited point-spread function[19,20] broadens with increasing wavelength, with its characteristic width scaling approximately as $\lambda/\mathrm{NA}$, where $\lambda$ is wavelength and $\mathrm{NA}$ is the numerical aperture (Fig. 2b). Accordingly, the calculated full width at half maximum increased from 162 nm at 440 nm to 204 nm at 555 nm and 272 nm at 740 nm. Shorter wavelengths therefore produce a narrower point-spread function, corresponding to higher spatial resolution for the same optical system. Second, scattering strength itself depends strongly on both particle size and illumination wavelength. In the Rayleigh regime, the scattering contribution scales approximately as $d^6/\lambda^4$, where $d$ is particle diameter and $\lambda$ is wavelength[21] (Fig. 2b). Scattering consequently increases rapidly with particle size and is stronger at shorter wavelengths.

Particle appearance in iSCAT is further determined by interference between the reference field and the field scattered by the nanoparticle (Fig. 2c). The detected intensity contains an interference term that depends on both the amplitudes of these fields and their relative phase. Changes in particle size can therefore modify not only scattering strength but also the resulting interferometric contrast. In our observations, increasingly large particles exhibited substantial changes in contrast, including contrast inversion for very large particles (Fig. 2c).

Together, these effects support the differential-observability hypothesis. The wavelength channels are physically coupled measurements of the same nanoparticle, yet wavelength-dependent diffraction, scattering strength, and interferometric phase alter how size-related optical information is manifested in each observation. Importantly, the size-related information is not partitioned into wavelength-exclusive features that are present in one channel and absent from another. Rather, much of the same underlying information is encoded across wavelengths, but with different degrees of observability: a cue that is clearly expressed in one wavelength may be present only as a subtle and difficult-to-extract manifestation in another. Different wavelengths therefore provide non-equivalent views of the same underlying particle information. Combining measurements across wavelengths can consequently improve inference by making these shared cues more readily learnable, providing a basis for multi-wavelength Fusion and, subsequently, for cross-wavelength knowledge transfer.

## Multi-wavelength fusion improves size-proxy prediction despite strong cross-wavelength correlation

We next examined whether the wavelength-dependent differences translate into complementary predictive information. Convolutional neural network (CNN) regression models were trained using individual 440, 555, and 740 nm observations as single-wavelength baselines and compared with a multi-wavelength Fusion model that combined all three bands. The three single-wavelength models achieved similar overall performance, with test $R^2$ values of 0.8706, 0.8709, and 0.8674 for 440, 555, and 740 nm, respectively (Fig. 3a). Their mean absolute error (MAE) and root mean square error (RMSE) values were also comparable. In contrast, the Fusion model achieved an $R^2$ of 0.9151 and reduced the MAE and RMSE to 0.828 and 1.551, respectively. The benefit of multi-wavelength sensing was also evident in the distribution of prediction errors across individual particles. The absolute-error distribution of the Fusion model was shifted toward lower values relative to all three single-wavelength models (Fig. 3b), indicating that the improvement was broadly distributed across the test samples rather than driven by a limited subset of particles.

We further examined how prediction performance varied across the particle-size proxy range (Fig. 3c). The relative performance of individual wavelengths varied modestly across the target range, with no single wavelength consistently outperforming the others. The 555 nm model generally achieved slightly lower errors in the medium-to-high range, while the 440 and 740 nm models exhibited comparable performance with modest differences across different size-proxy intervals. Importantly, the Fusion model consistently achieved lower errors than the single-wavelength models across all five target intervals, with particularly pronounced improvements at higher target values. These results suggest that combining wavelength-dependent observations provides additional predictive information that cannot be fully recovered from any individual wavelength. By integrating optical cues across multiple bands, the Fusion model forms a more informative representation of the nanoparticle, improving the accuracy and robustness of size-proxy prediction.

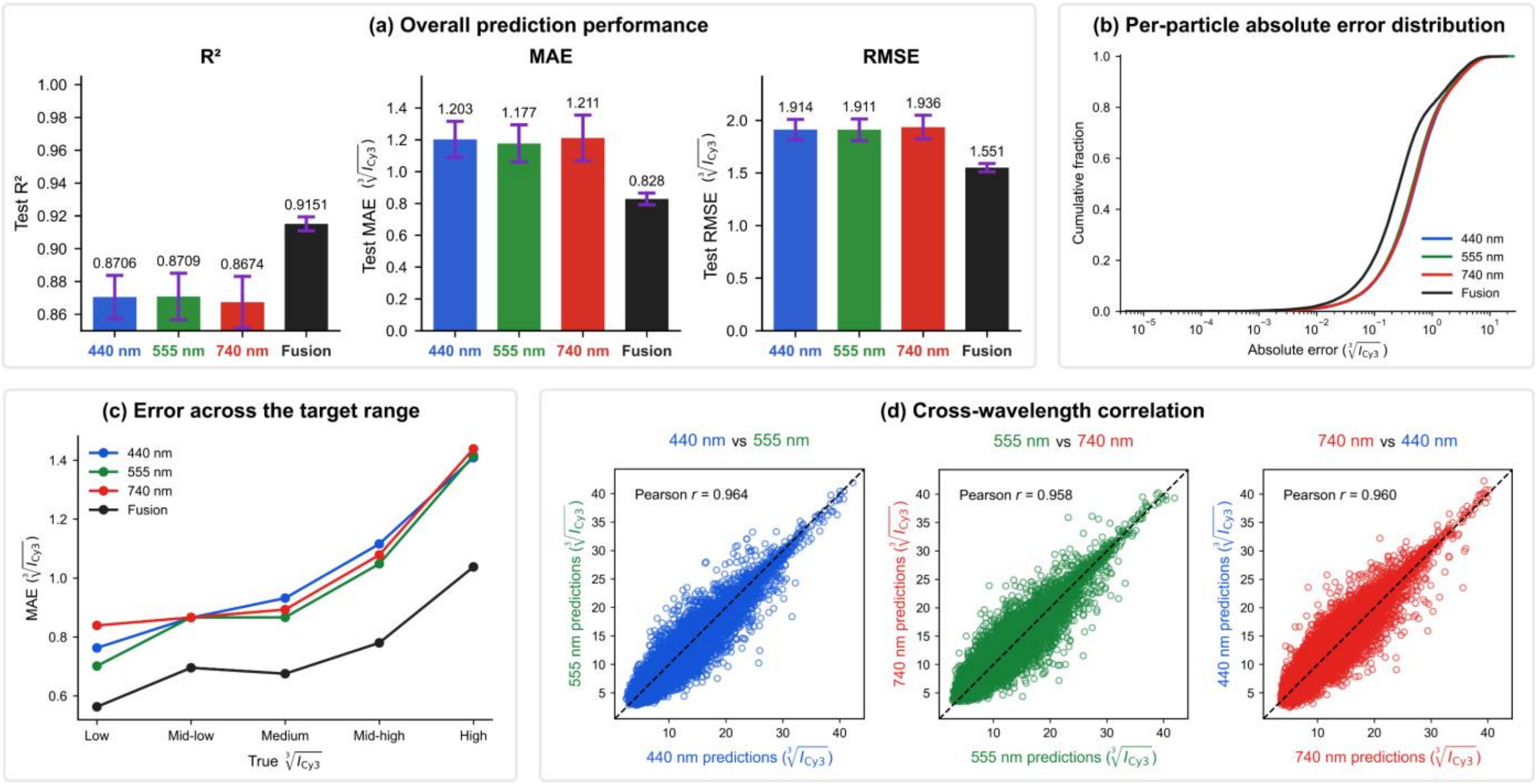

**Fig. 3 | Multi-wavelength fusion improves nanoparticle size-proxy prediction despite strong cross-wavelength correlation.** **a**, Test-set performance of single-wavelength models using 440, 555, or 740 nm measurements and a multi-wavelength Fusion model. Bars show the mean performance across the top 30 Optuna trials ranked by validation objective, and error bars indicate the corresponding standard deviation. Performance is reported using $R^2$, mean absolute error (MAE) and root mean square error (RMSE) for prediction of the size proxy $y = \sqrt[3]{I_{Cy3}}$. **b**, Empirical cumulative distribution of per-particle absolute prediction error for the best-performing single-wavelength and Fusion models on the test set. **c**, MAE across the target range, computed within quintiles of the true size proxy, for the best-performing models. **d**, Pairwise correlation between predictions from the best-performing single-wavelength models at 440, 555, and 740 nm. Dashed lines indicate the identity relationship; Pearson correlation coefficients are shown in each panel.

We then asked whether this complementarity coexisted with redundancy across wavelengths. Predictions from the independently trained single-wavelength models showed consistently strong cross-wavelength agreement, with Pearson correlation coefficients of approximately $r = 0.96$ across all wavelength pairs (Fig. 3d). These strong correlations indicate that the individual wavelength channels capture substantially overlapping size-related information, supporting the redundancy hypothesis. Together, the superior performance of multi-wavelength Fusion and the strong agreement among single-wavelength predictions reveal that the wavelength channels are both complementary and redundant. Each band provides a distinct optical view of the same particle, yet much of the underlying size-related information is shared across wavelengths. This combination provides the basis for testing whether information learned from multiple wavelengths can be transferred to improve reduced-wavelength inference.

## CrossWave recovers multi-wavelength performance through knowledge distillation

We next tested whether the shared information across wavelengths could be transferred from a multi-wavelength teacher to student models operating on a single wavelength through CrossWave. CrossWave consistently improved prediction performance across all three wavelength configurations relative to their corresponding single-wavelength baselines (Fig. 4a). The improvement was particularly pronounced for the 440 and 555 nm models. CrossWave increased $R^2$ from 0.8706 to 0.8966 at 440 nm and from 0.8709 to 0.8967 at 555 nm, while reducing MAE from 1.203 to 0.913 and from 1.177 to 0.887, respectively. The 740 nm model also improved, although to a lesser extent, with $R^2$ increasing from 0.8674 to 0.8859 and MAE decreasing from 1.211 to 1.016. Similar trends were observed for RMSE. Among the reduced-wavelength configurations, CrossWave at 555 nm achieved the highest predictive accuracy, narrowing the performance gap with the multi-wavelength Fusion model while requiring only a single wavelength at inference.

To quantify how much of the benefit of multi-wavelength sensing was retained after distillation, we calculated the fraction of the Fusion advantage recovered by each CrossWave model (Fig. 4b). CrossWave at 555 nm recovered approximately 58% of the Fusion advantage in $R^2$, 83% of the MAE reduction, and 56% of the RMSE reduction. Similar improvements were observed at 440 nm, where CrossWave recovered 58%, 77%, and 56% of the corresponding Fusion advantages, respectively. Recovery was lower at 740 nm, reaching 39% for $R^2$, 51% for MAE, and 36% for RMSE. These results demonstrate that knowledge distillation enables single-wavelength models to recover a meaningful fraction of the predictive benefit provided by multi-wavelength sensing, although the extent of recovery depends on the retained wavelength.

We next examined whether the performance gains were accompanied by changes in the learned representations. Principal component analysis (PCA) of the latent features showed a more ordered arrangement of particles across the size-proxy range in the Fusion representation, with particles progressing from smaller to larger size-proxy values and showing clearer separation between adjacent size intervals (Fig. 4c). The baseline single-wavelength representations showed less organized separation across size-proxy intervals, whereas the CrossWave representations, particularly at 440 and 555 nm, more closely resembled the structure observed for Fusion. This suggests that the reduced-wavelength student learned from the multi-wavelength teacher to organize size-related information more effectively in its latent representation.

We quantified this representational similarity using linear centered kernel alignment (CKA) between each single-wavelength representation and the Fusion representation (Fig. 4d). CrossWave substantially increased representation similarity at 440 nm, from 0.740 to 0.941, and at 555 nm, from 0.858 to 0.939. The increase was smaller at 740 nm, from 0.814 to 0.886. The wavelength dependence of these changes paralleled the differences in recovered Fusion advantage, with stronger representational alignment accompanying larger performance gains at 440 and 555 nm. Together, the PCA and CKA analyses support the transferability hypothesis, showing that CrossWave not only improves prediction accuracy but also shifts the reduced-wavelength representation toward that learned from multi-wavelength observations.

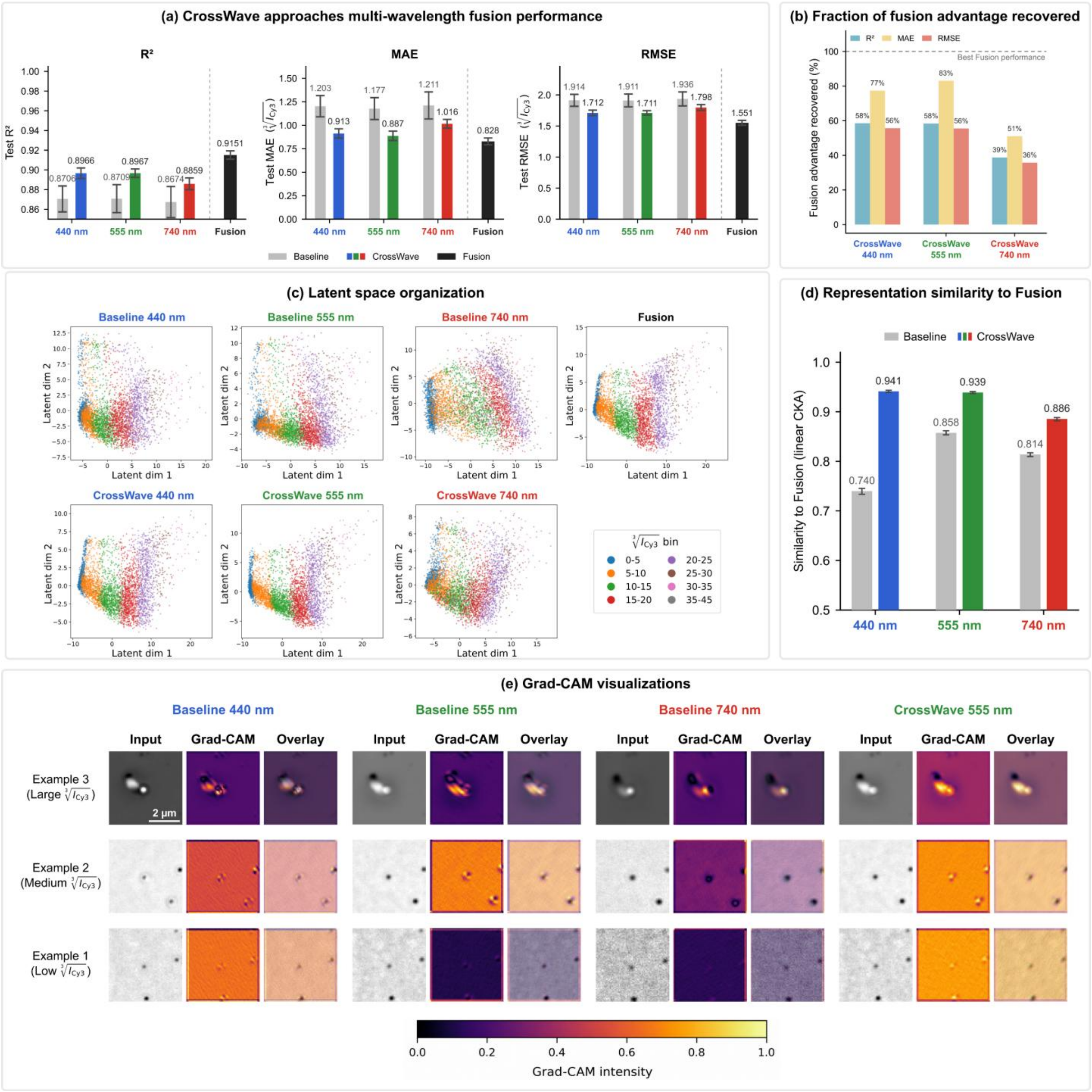

**Fig. 4 | CrossWave transfers multi-wavelength knowledge to reduced-wavelength nanoparticle inference.** **a**, Test-set performance of single-wavelength baseline models, CrossWave students at 440, 555 and 740 nm, and the multi-wavelength Fusion model. Bars show the mean performance across the top 30 Optuna trials ranked by validation objective, with error bars indicating the corresponding standard deviation. Performance is reported using $R^2$, mean absolute error (MAE) and root mean square error (RMSE) for prediction of the size proxy $y = \sqrt[3]{I_{Cy3}}$. **b**, Fraction of the Fusion performance advantage recovered by CrossWave relative to the corresponding single-wavelength baseline for $R^2$, MAE and RMSE; 100% denotes full recovery of the Fusion performance advantage relative to the corresponding baseline. **c**, Principal component analysis (PCA) projections of latent representations from the single-wavelength baselines, CrossWave students, and the Fusion model, colored by bins of the size proxy. PCA was performed separately for each model to illustrate latent-space organization. **d**, Similarity of baseline and CrossWave latent representations to the fusion representation, quantified using linear centered kernel alignment (CKA) on the original full-dimensional embeddings. Error bars indicate 95% bootstrap confidence intervals. **e**, Grad-CAM visualizations for representative particles spanning low, medium, and high size-proxy ranges. Input images, Grad-CAM maps, and overlays are shown for the 440, 555, and 740 nm baseline models and the CrossWave 555 nm student to illustrate differences in spatially salient regions used for prediction.

Gradient-weighted class activation mapping (Grad-CAM) visualization provided a complementary view of how this representational transfer affected the spatial response of the model (Fig. 4e). Across representative particles spanning low, medium, and high size-proxy values, the single-wavelength baseline models tended to focus on fragmented and partial regions of the nanoparticle. In contrast, the CrossWave 555 nm model exhibited broader and more spatially coherent activation over the particle. This suggests that cross-wavelength distillation helps the reduced-wavelength student capture a more comprehensive representation of the nanoparticle from a single-wavelength observation.

Overall, these results support the transferability hypothesis: information learned from multi-wavelength observations can be transferred to a model operating with reduced spectral sensing. CrossWave consistently improves prediction accuracy across all three wavelengths, recovers a meaningful fraction of the multi-wavelength Fusion advantage, and increases latent representation similarity to the Fusion teacher. The accompanying changes in latent-space organization and spatial activation further suggest that the predictive improvement is associated with a recalibration of reduced-wavelength representations through multi-wavelength supervision.

## CrossWave simplifies deployment and increases measurement throughput

We next considered how reduced-wavelength inference translates into practical changes in the microscopy workflow. Conventional multi-wavelength deployment requires multiple or tunable illumination sources, wavelength or filter switching, wavelength-specific configuration tuning, and registration of fields of view (FOVs) acquired across different wavelengths before prediction with the Fusion model (Fig. 5a). In contrast, CrossWave transfers knowledge from a richer multi-wavelength configuration during training to a reduced-wavelength configuration for inference. The reduced sensing configuration therefore requires fewer illumination wavelengths and fewer wavelength-dependent acquisition steps than conventional multi-wavelength deployment. In our experiment, reduced-sensing deployment was demonstrated using a single retained wavelength, with the CrossWave 555 nm model substantially narrowing the performance gap to multi-wavelength Fusion while requiring only a single wavelength at inference. This configuration allows the deployed system to operate with a fixed illumination source and a single acquisition setting, eliminating wavelength switching and reducing repeated tuning, alignment, and registration steps.

Reducing the number of wavelength acquisitions also shortens the measurement cycle. In the acquisition workflow established in our experiments, a single 555 nm measurement required approximately 10 s per FOV, compared with approximately 25 s for two-wavelength acquisition and 40 s for three-wavelength acquisition, corresponding to an approximately 60% reduction relative to two-wavelength fusion (Fig. 5b). Thus, deploying the CrossWave 555 nm model significantly reduces the acquisition time required for each FOV relative to multi-wavelength sensing, directly leading to higher measurement throughput.

These changes have broader practical implications for microscopy deployment (Fig. 5c). A fixed single-wavelength configuration can simplify the optical system by reducing the need for multiple illumination sources and wavelength-switching components. Fewer configuration and registration steps can also reduce operator intervention. Together with the shorter acquisition cycle, these changes may facilitate higher-throughput measurements and improve the accessibility of the imaging workflow, particularly in settings where system complexity and operational demands constrain deployment. CrossWave provides these advantages by shifting spectral complexity from the deployed optical system to the training process: multi-wavelength measurements provide richer supervision during model development, while inference uses only the reduced wavelength configuration required by the student model.

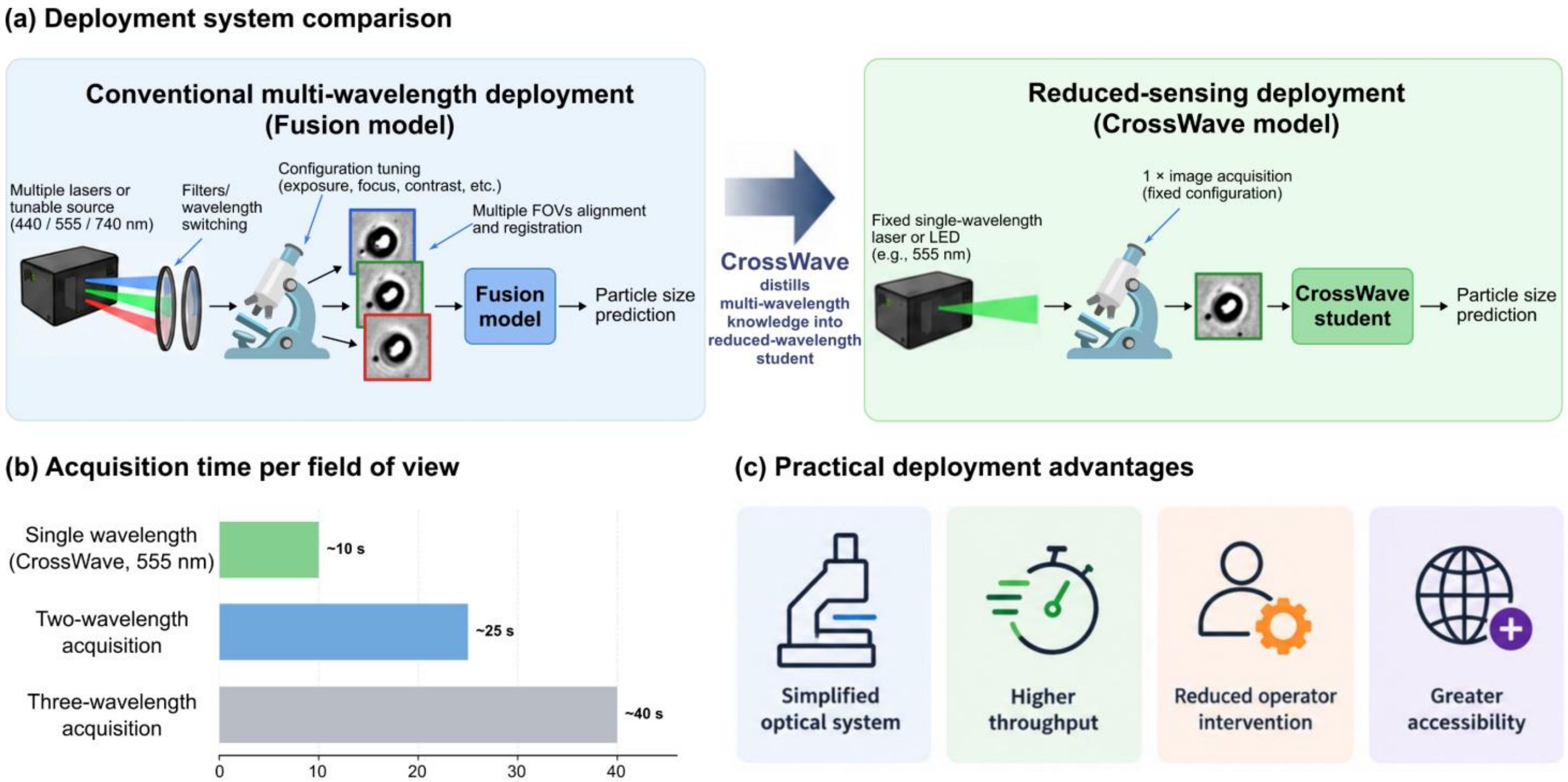

**Fig. 5 | CrossWave enables reduced-sensing deployment and decreases multi-wavelength acquisition burden.** **a,** Comparison of conventional multi-wavelength deployment with reduced-sensing CrossWave deployment for nanoparticle sizing. Conventional fusion requires wavelength-resolved image acquisition before multi-wavelength inference, whereas CrossWave distills knowledge from the multi-wavelength teacher into a reduced-wavelength student during training, enabling inference from a fixed single-wavelength source (e.g., 555 nm). **b,** Representative acquisition time per field of view (FOV) for the present large-FOV imaging setup. Note that acquisition times are setup- and FOV-dependent. **c,** Practical advantages of reduced-sensing deployment, including simplified optics, higher throughput, reduced operator intervention, and greater accessibility.

## CrossWave generalizes to microscale breast-tumor virtual staining

Having established CrossWave in nanoscale particle characterization, we next tested whether the same cross-wavelength knowledge-transfer principle generalizes to a structurally and semantically distinct microscopy task. We used a breast-tissue virtual-staining dataset consisting of multispectral autofluorescence (MAF) images and corresponding hematoxylin and eosin (H&E) images[5] (Fig. 6a). The MAF input comprised three autofluorescence channels defined by their filter sets: DAPI (377/50 nm excitation, 477/60 nm emission), SpGr (494/20 nm excitation, 527/20 nm emission), and SpOr (543/22 nm excitation, 586/20 nm emission). These spectrally distinct channels sample different components of the tissue autofluorescence and therefore provide complementary optical contrast.

We adapted CrossWave to an E-CycleGAN architecture for virtual H&E generation (Fig. 6b). A pretrained and fixed teacher E-CycleGAN received the full MAF input, whereas the student E-CycleGAN received only the DAPI channel. The student retained the original adversarial and cycle-consistency objectives and additionally learned from the multi-channel teacher through feature- and prediction-level distillation. CrossWave therefore transfers information available from the richer MAF observations into a model that operates with reduced spectral input, without requiring the omitted SpGr and SpOr channels at inference.

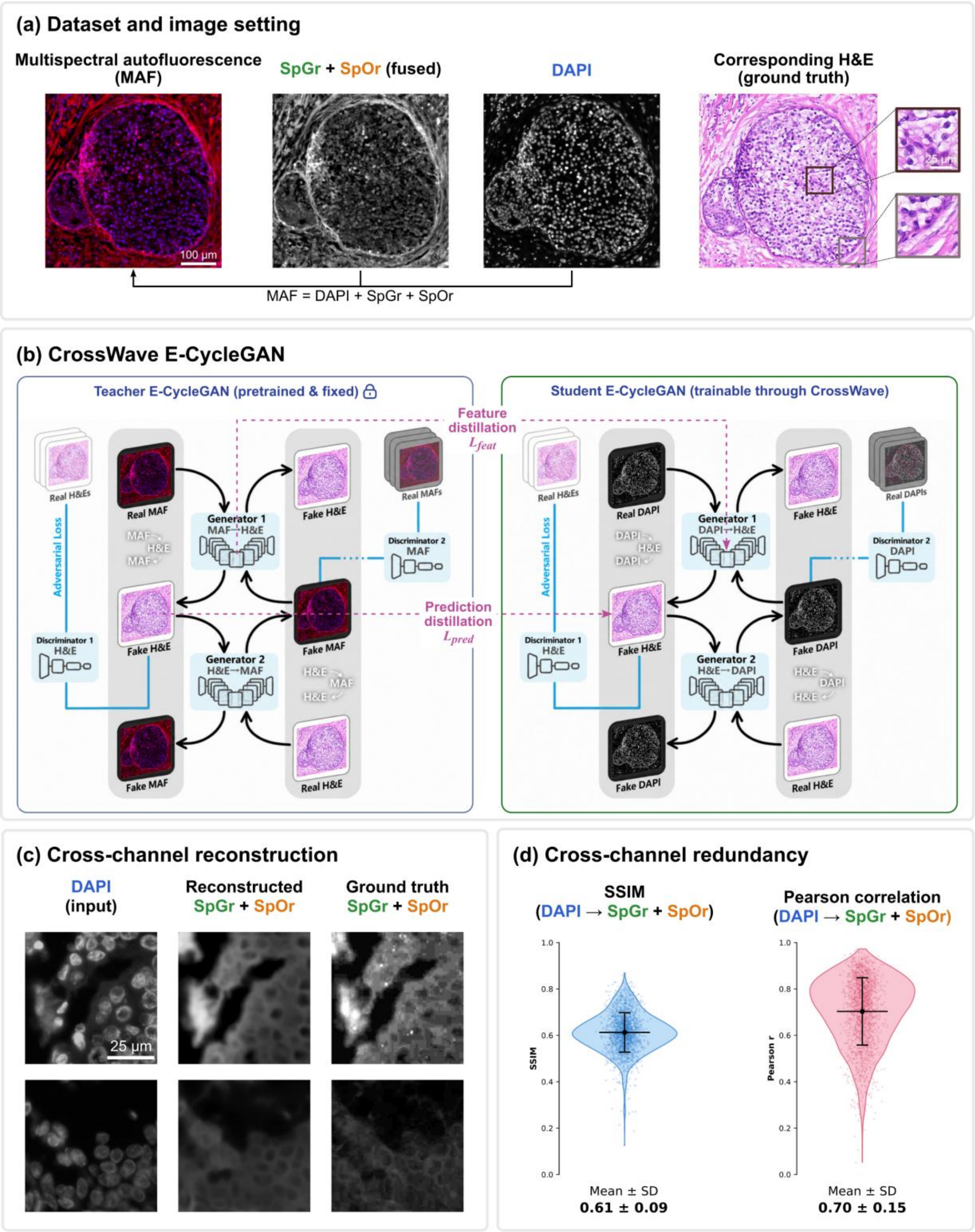

**Fig. 6 | CrossWave formulation and cross-channel redundancy in multispectral autofluorescence (MAF)-based virtual H&E staining.** a, Dataset and imaging setting. Representative MAF imaging is decomposed into the DAPI channel and the fused SpGr + SpOr signal, with the corresponding chemically stained H&E image shown as ground truth. MAF therefore provides the privileged multi-channel input used by the teacher, whereas DAPI alone represents the reduced acquisition available to the CrossWave student at deployment. b, Application of CrossWave to the E-CycleGAN virtual-staining framework. The pretrained and fixed teacher E-CycleGAN receives MAF input, while the trainable student E-CycleGAN receives DAPI only. CrossWave transfers privileged information from teacher to student through feature distillation between intermediate generator representations and prediction distillation between their virtual H&E outputs. For visual clarity, the E-CycleGAN cycle-consistency, saliency, and feature-map losses are omitted from the schematic because these losses are applied identically in both teacher and student branches. c, Representative cross-channel reconstruction examples showing DAPI input, fused SpGr + SpOr reconstructed from DAPI, and the corresponding ground-truth fused SpGr + SpOr, illustrating the extent to which information in the fused SpGr + SpOr channel can be inferred from DAPI alone. d, Quantitative assessment of cross-channel redundancy using per-image structural similarity index measure (SSIM) and Pearson correlation between reconstructed and ground-truth fused SpGr + SpOr images. Distributions are shown across test images, with black markers and error bars indicating mean ± standard deviation (SSIM, 0.61 ± 0.09; Pearson $r$, 0.70 ± 0.15).

Before evaluating virtual-staining performance, we examined whether the autofluorescence channels contained sufficient shared information to support knowledge transfer. We trained a U-Net to reconstruct the combined SpGr and SpOr signal from the DAPI channel alone and compared the reconstructed images with the corresponding measured channels (Fig. 6c). The reconstructed images reproduced major tissue structures visible in the ground-truth SpGr+SpOr observations, indicating that part of the information carried by these channels was also encoded in the DAPI measurement.

This cross-channel relationship was quantified across the dataset (Fig. 6d). DAPI-based reconstruction of SpGr+SpOr achieved a mean structural similarity index (SSIM) of $0.61 \pm 0.09$, while the reconstructed and measured signals showed a mean Pearson correlation of $0.70 \pm 0.15$. Notably, the DAPI and SpGr+SpOr images appear visually distinct and emphasize different tissue structures, yet a substantial fraction of the SpGr+SpOr signal could still be predicted from DAPI alone. This suggests that the channels encode different optical manifestations of shared underlying tissue organization rather than entirely independent information. Nuclear distribution and morphology captured by the DAPI-filtered autofluorescence may therefore provide indirect information about surrounding tissue architecture that is expressed differently in the SpGr and SpOr channels. The reconstruction is incomplete, consistent with the presence of channel-specific information, but the relatively high structural and intensity agreement indicates sufficient cross-channel redundancy to support knowledge transfer. The breast-tissue dataset therefore provides a second setting in which spectrally distinct observations share information about the same underlying biological structure, allowing us to test whether CrossWave can transfer multi-wavelength knowledge to reduced-sensing virtual staining.

## CrossWave improves reduced-wavelength virtual staining while preserving tissue morphology

We next evaluated whether cross-wavelength knowledge transfer improved virtual H&E generation from the reduced DAPI input. Representative examples showed that the DAPI-only baseline reproduced the overall tissue layout but generated less faithful local morphology and staining patterns than the multi-channel MAF teacher (Fig. 7a). CrossWave DAPI produced virtual H&E images that more closely resembled both the teacher output and the corresponding standard H&E, including improved preservation of local cellular and stromal structures in the zoomed regions. This improvement was also reflected in distribution-level image-quality metrics (Fig. 7b). Relative to the DAPI-only baseline, CrossWave reduced the Fréchet inception distance (FID) from 27.89 to 24.33 and the kernel inception distance (KID) from 0.0212 to 0.0157. The MAF teacher achieved the best overall scores, with an FID of 22.64 and a KID of 0.0134. CrossWave therefore recovered a substantial portion of the quality advantage provided by the full multispectral input while operating from DAPI alone.

Because perceptual similarity metrics do not directly assess whether diagnostically relevant tissue morphology is preserved, we further compared morphological feature distributions between CrossWave virtual H&E and ground-truth H&E (Fig. 7c). CrossWave showed high distributional overlap for cell area, eccentricity, and circularity, as well as for nuclear area, eccentricity, circularity, maximum caliper, perimeter, and nucleus-to-cell area ratio. Most overlap values exceeded 0.96, with several approaching 0.99. The lowest agreement was observed for mean eosin optical density, with an overlap of 0.867, indicating that staining intensity remained less faithfully reproduced than geometric morphology.

Together, these results show that CrossWave improves reduced-wavelength virtual staining relative to the DAPI-only baseline while preserving the morphological characteristics of the corresponding H&E images. The remaining gap to the MAF teacher indicates that the omitted autofluorescence channels still contain information that cannot be fully recovered from DAPI alone, consistent with the incomplete cross-channel redundancy observed in Fig. 6. More broadly, the virtual-staining study extends CrossWave from nanoscale scalar regression in iSCAT to microscale image-to-image translation in breast-tissue microscopy. This cross-task generalization supports the applicability of cross-wavelength knowledge distillation beyond a single optical system, imaging scale, or prediction target.

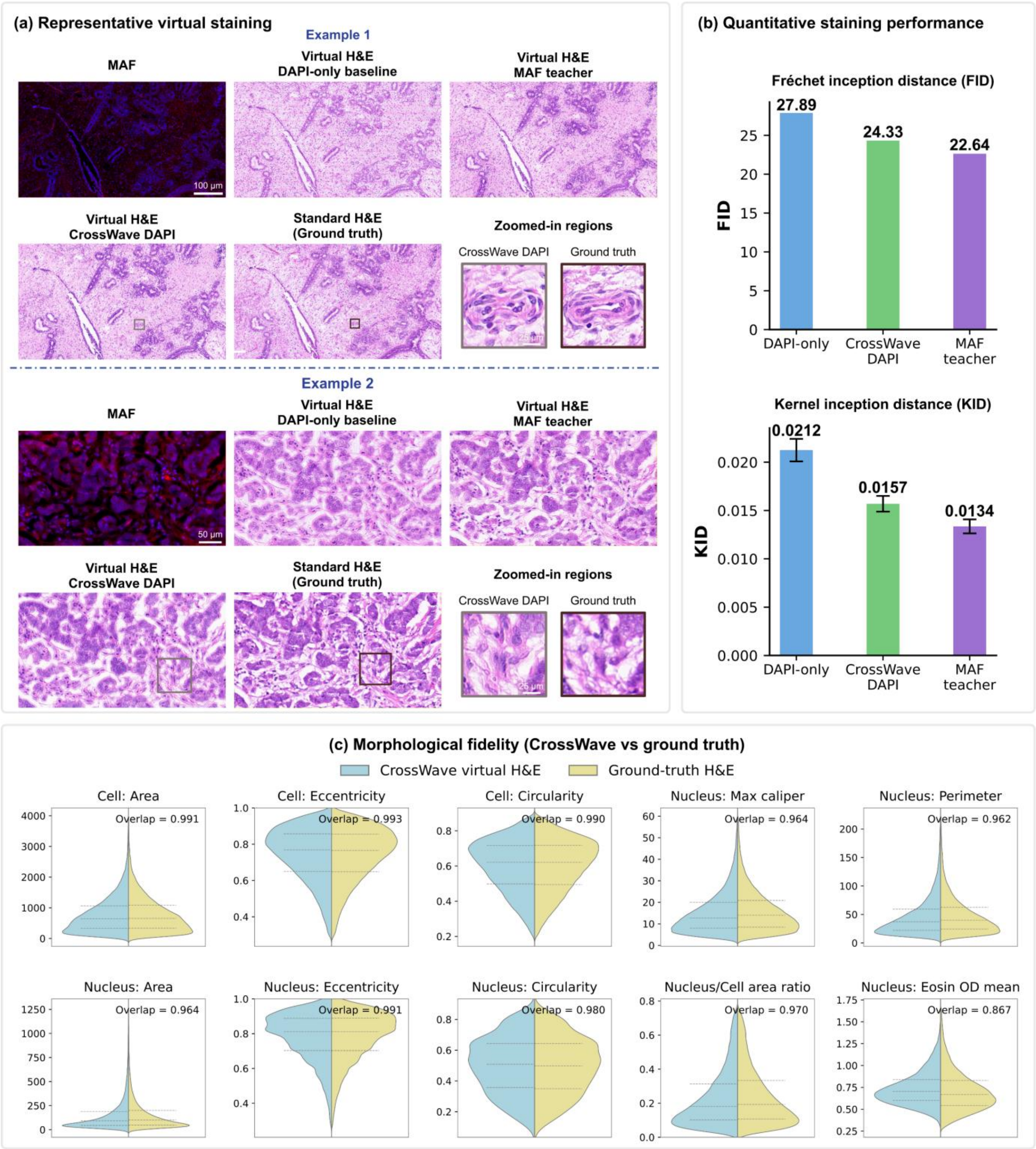

**Fig. 7 | CrossWave improves reduced-sensing virtual H&E staining while preserving histopathological morphology.** **a,** Representative virtual-staining results from two tissue regions. For each example, the multispectral autofluorescence (MAF) input is shown together with virtual H&E generated by the DAPI-only baseline, the full-MAF teacher, and the CrossWave DAPI student, alongside the corresponding standard H&E image used as ground truth. Enlarged regions compare CrossWave predictions with standard H&E at higher magnification, illustrating preservation of cellular and nuclear morphology despite using DAPI alone at inference. **b,** Quantitative comparison of staining performance using Fréchet inception distance (FID) and kernel inception distance (KID), for which lower values indicate greater similarity to the standard H&E distribution. CrossWave improves over the DAPI-only baseline (FID, 24.33 vs 27.89; KID, 0.0157 vs 0.0212) and approaches the performance of the privileged full-MAF teacher (FID, 22.64; KID, 0.0134). Error bars for KID indicate the variability across repeated evaluations. **c,** Morphological fidelity of CrossWave virtual H&E relative to standard H&E across ten cellular, nuclear, and staining-related features. The violin plots compare the distributions of cell area, cell eccentricity, cell circularity, nucleus maximum caliper, nucleus perimeter, nucleus area, nucleus eccentricity, nucleus circularity, nucleus-to-cell area ratio, and nucleus eosin optical-density mean. Distribution overlap coefficients are indicated within each subplot and range from 0.867 to 0.993, demonstrating close agreement between CrossWave-generated and ground-truth morphology across most evaluated features.

## Discussion

CrossWave reframes spectral redundancy in microscopy as a resource for reduced-sensing inference rather than a property to be handled only through fusion, reconstruction, or band selection (Fig. 8). In conventional multi-wavelength workflows, correlated spectral measurements are typically retained and combined at inference, or alternatively reduced through band selection or computational recovery of missing channels. CrossWave takes a different approach: auxiliary wavelengths are used as privileged supervision during training and can subsequently be removed from the deployed sensing configuration. In this sense, CrossWave shifts spectral complexity from deployment to the learning process.

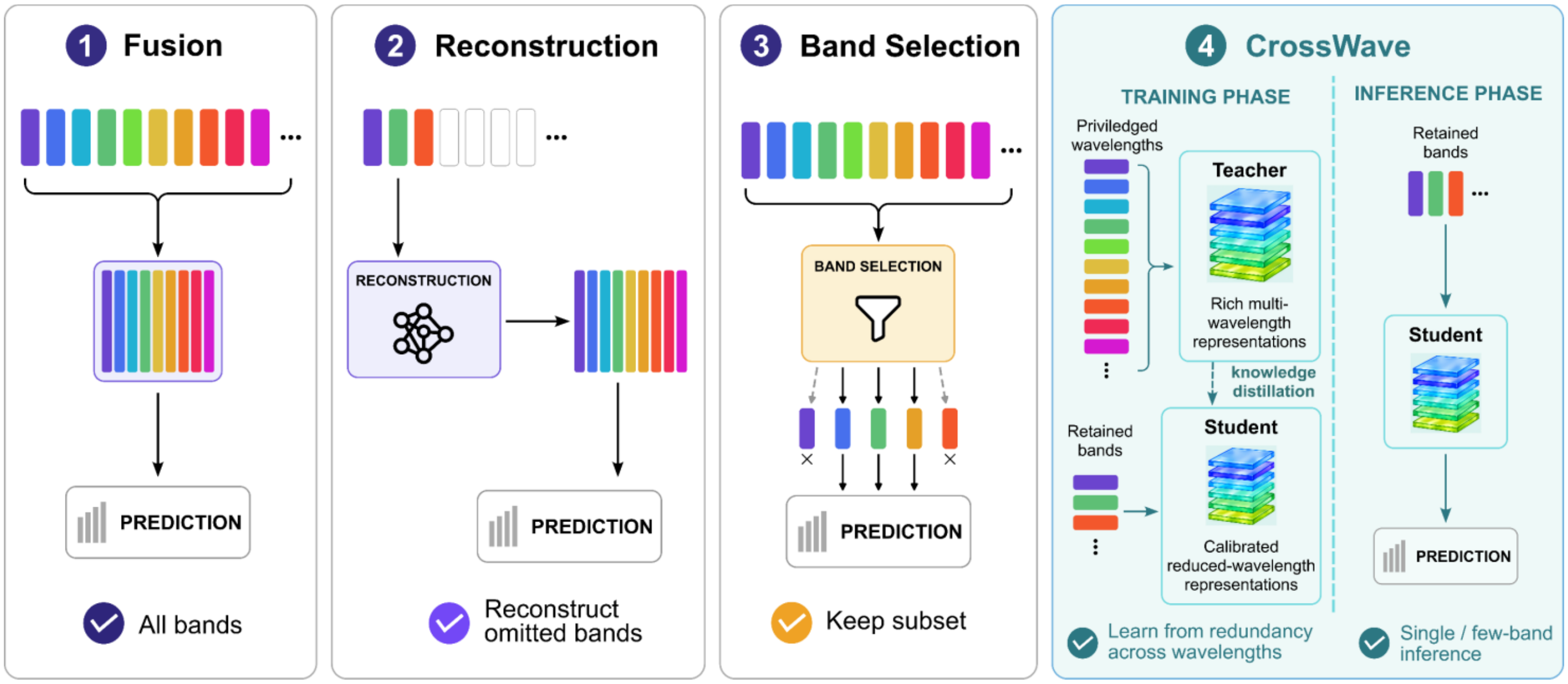

**Fig. 8 | Conceptual comparison of CrossWave with existing multi-band paradigms.** Fusion retains and combines all spectral bands for downstream prediction. Reconstruction-based approaches estimate omitted bands before prediction, while band-selection methods retain only a subset of the available measurements. CrossWave instead uses the full multi-wavelength information during training as privileged supervision for a reduced-sensing student through knowledge distillation. At inference, only the retained band or bands are required for prediction, shifting spectral complexity from deployment to the learning process.

The results support a physical and representational explanation for why this transfer is possible. In the nanoparticle study, the three iSCAT wavelength channels observed the same underlying particles but expressed size-related optical cues differently because of wavelength-dependent diffraction, scattering strength, and interferometric contrast. At the same time, predictions from independently trained single-wavelength models were highly correlated, indicating substantial overlap in the size-related information encoded across bands. These two properties, redundancy and differential observability, are complementary rather than contradictory. The wavelengths share information about the same underlying state, but that information is expressed with different saliency across spectral bands. This creates a setting in which a multi-wavelength teacher can provide useful guidance to a reduced-wavelength student without requiring the omitted wavelengths to be reproduced explicitly.

The latent-space analyses further suggest that CrossWave acts through representation calibration rather than through prediction regularization alone. PCA showed that the reduced-wavelength students learned a more ordered size-related latent organization after distillation, more closely resembling the representation learned by the multi-wavelength teacher. Linear CKA provided a quantitative measure of this alignment, with substantially increased similarity to the Fusion representation for the CrossWave 440 and 555 nm students. Grad-CAM analysis was consistent with the same interpretation at the spatial level: after distillation, the CrossWave 555 nm student exhibited broader and more spatially coherent particle-associated activation than the corresponding single-wavelength baselines. Together, these observations indicate that prediction- and feature-level distillation can guide the student toward a more comprehensive representation of the particle from reduced spectral input.

The strength of this transfer was also wavelength-dependent. CrossWave recovered a larger fraction of the Fusion advantage for 440 and 555 nm than for 740 nm, and the CKA analysis showed correspondingly stronger representational alignment with the teacher for the former two wavelengths. This suggests that spectral redundancy is not always uniform across wavelengths. A retained wavelength must contain sufficient information about the underlying target state for teacher guidance to be useful, and the degree of transfer may depend on how strongly the relevant optical cues are expressed in that band. The balanced performance of the 555 nm baseline across the particle-size range may partly explain why the CrossWave 555 nm student benefited particularly strongly from distillation. More generally, these results imply that reduced-sensing design should consider not only how many wavelengths are retained, but also which wavelengths provide the most informative basis for knowledge transfer.

This perspective is important for microscopy system design because reduced-sensing inference can translate into simpler acquisition workflows. By using richer multi-wavelength measurements during model development while retaining only a reduced wavelength configuration at deployment, CrossWave can decrease wavelength switching, repeated configuration, alignment, and registration requirements. In our single-wavelength demonstration, the CrossWave 555 nm model approached the performance of the three-wavelength Fusion model while requiring only one acquisition per FOV. Such reductions can shorten acquisition time, simplify illumination and control requirements, and reduce operator intervention, which may benefit applications where throughput or instrumentation complexity constrain deployment. However, these gains will depend on the optical platform: systems requiring sequential wavelength switching and repeated configuration are likely to benefit more than systems capable of rapid simultaneous spectral acquisition.

The breast-tissue virtual-staining study demonstrates that the CrossWave principle is not restricted to nanoparticle regression or to iSCAT. In this second setting, DAPI and the SpGr and SpOr autofluorescence channels appeared visually different, yet the latter could be partially reconstructed from DAPI alone, indicating substantial cross-channel redundancy despite their different contrast mechanisms. CrossWave was then adapted from a CNN-based regression model to an E-CycleGAN for image-to-image translation. Distillation from the full multispectral teacher improved virtual H&E generation from DAPI alone, reducing both FID and KID relative to the DAPI-only baseline while preserving strong agreement in morphological feature distributions with ground-truth H&E. The fact that the same principle improves both nanoscale scalar prediction and microscale image synthesis supports the broader idea that cross-wavelength knowledge transfer can be useful across different microscopy tasks, model architectures, and spatial scales.

Together, the two case studies illustrate two distinct settings in which cross-wavelength knowledge transfer can be useful. In the nanoparticle system, size-related optical cues are present across wavelengths but differ in their observability; CrossWave therefore helps the reduced-wavelength model extract information that is already encoded in its input but is expressed more weakly. In the breast-tissue system, the optical cues expressed in one autofluorescence channel may not be directly visible in another. However, because these channels remain statistically coupled through the underlying tissue structure, CrossWave can learn cross-wavelength relationships that allow information associated with the omitted channels to be inferred from features present in the retained measurement. These two settings suggest that CrossWave can support both enhanced extraction of weak optical cues and inference from correlated cross-wavelength structure.

The virtual-staining results also illustrate an important boundary of the approach. CrossWave improved the reduced-input student but did not fully match the multispectral teacher, consistent with the incomplete redundancy measured among the autofluorescence channels. The omitted channels therefore contain information that is not fully inferable from DAPI alone. This is expected: CrossWave does not eliminate the fundamental information limits of the retained sensing configuration. Its effectiveness depends on the existence of sufficient overlap between retained and omitted measurements, together with useful differential observability that can be exploited during training. In settings where the omitted wavelength contains largely independent biochemical or structural information, knowledge transfer may provide only limited gains.

Several additional limitations should be considered. First, the present study evaluates CrossWave in two microscopy applications, and broader validation across optical modalities and biological systems will be necessary to establish the generality of the framework. Second, the breast-tissue study was designed primarily as a cross-domain demonstration and was less extensive than the nanoparticle analysis. Prospective evaluation using independent clinical datasets and pathology-oriented endpoints will be needed before drawing conclusions about diagnostic utility. Third, multi-wavelength acquisition is still required during training to construct the teacher and provide privileged supervision. CrossWave therefore reduces deployment sensing rather than eliminating the need for rich measurements during dataset generation. Finally, the degree of achievable reduction is expected to depend on the physical or biological coupling between wavelength channels, the choice of retained wavelengths, and the acquisition architecture of the microscopy system.

These limitations point to several directions for future work. CrossWave could be extended from single-wavelength students to arbitrary reduced-wavelength configurations, allowing sensing reduction to be optimized continuously rather than treated as an all-or-one choice. Adaptive wavelength selection could further identify the smallest retained subset that preserves a desired level of inference performance. Future work could develop principled sensor-selection and acquisition-configuration strategies that identify the most informative reduced wavelength set before deployment. Information-theoretic criteria, sensitivity analysis, or other physics-informed measures could be used to quantify redundancy and complementary observability across wavelengths, helping determine which channels should be retained and how acquisition parameters should be configured. Evaluation across other spectral, fluorescence, scattering, and label-free microscopy modalities will also be important for determining where cross-wavelength redundancy is sufficiently strong to support transfer. For biomedical applications, prospective studies should assess whether reduced-sensing models preserve clinically relevant structures and decisions, rather than relying only on image-similarity metrics.

Overall, CrossWave provides a framework for converting redundant spectral measurements into training-time supervision for reduced-sensing microscopy. By exploiting information that is shared across wavelengths but expressed differently in each observation, the approach enables a reduced sensing configuration to benefit from richer multi-wavelength measurements without requiring those measurements at deployment.

# Methods

## Nanoparticle imaging and experimental details

LNPs were prepared in-house using a Moderna-like formulation comprising SM-102, DSPC, cholesterol, and DMG-PEG2000 at a molar ratio of 50:10:38.5:1.5, with an N:P ratio of 6:1 between ionizable-lipid amine groups and nucleic-acid phosphate groups. Particles were formed by manual pipette mixing rather than controlled microfluidic mixing to intentionally generate a heterogeneous population spanning a broad size range. For the dataset used in the size-photometry experiments, the encapsulated cargo consisted of a 21-nucleotide DNA barcode carrying a covalently attached Cy3 fluorophore. The Cy3-labelled oligonucleotide was purchased pre-labelled from Integrated DNA Technologies (IDT) and was incorporated as cargo during LNP formation.

LNPs were immobilized by adsorption onto poly-L-lysine-coated #1.5 glass coverslips (24 × 60 mm) assembled into a custom polydimethylsiloxane (PDMS) flow cell. Coverslips were incubated with 0.05% poly-L-lysine in pH 8.4 borate buffer for 10 min, rinsed with deionized water, baked at 60 °C for 30 min, and stored under vacuum until use. LNP suspension was introduced into the flow cell and allowed to adsorb to the positively charged surface. Unbound particles were removed by washing with phosphate-buffered saline (PBS), and the immobilized particles were imaged in PBS.

iSCAT was performed on a Nikon Ti2-E inverted microscope using a Nikon 100× Plan Apo Lambda oil-immersion objective with a numerical aperture of 1.45 and the microscope's built-in 1.5× intermediate magnification, giving a nominal total magnification of 150×, closely following the previously published protocol[18]. Images were acquired using a Prime 95B scientific complementary metal-oxide-semiconductor (sCMOS) camera with an 11-μm physical pixel size, corresponding to an effective sample-plane pixel size of approximately 73.3 nm.

The same immobilized particles were imaged sequentially using 440, 555, and 740 nm illumination from a Lumencor SPECTRA X LED light engine operated at the maximum software power setting for each channel. Approximate single-frame exposure times were 9 ms at 440 nm, 5 ms at 555 nm, and 30 ms at 740 nm. For each wavelength, 200 frames were acquired and averaged to generate the final iSCAT image.

Cy3 fluorescence was excited using the 555 nm channel of the Lumencor SPECTRA X at the maximum software power setting. Fluorescence collection used a Semrock FF409/493/573/652/759-SP01 pentapass dichroic and FF01-432/515/595/681/809 pentapass emission filter, together with an additional 595/40-nm emission filter placed in front of the camera. Each fluorescence frame was acquired with a 200-ms exposure, and eight frames were averaged. In total, five independent imaging experiments were conducted, with 20 FOVs acquired per experiment. For each FOV, the same sample region was imaged at 440, 555, and 740 nm and in the Cy3 fluorescence channel.

For each registered particle, Cy3 fluorescence intensity was quantified as the peak single-pixel intensity at the particle location after Gaussian smoothing with $\sigma = 1$ pixel. Because Cy3 was covalently attached to the encapsulated oligonucleotide cargo, the fluorescence signal provided a particle-level measure of cargo-associated fluorescence. The cube root of Cy3 intensity was used as a size-related proxy, based on the expected volumetric scaling of encapsulated cargo with particle size.

Flat-field correction was applied to the iSCAT images. For each wavelength, a flat-field reference was generated from images acquired at 120 randomly selected coverslip positions, with eight-frame averaging at each location, followed by median projection. Each raw iSCAT image was divided pixel-wise by the corresponding flat-field image. A secondary pseudo-flat-field correction was then applied by strongly Gaussian-blurring the normalized image and dividing by the resulting low-frequency background estimate.

## Size-proxy definition

Particle size was represented using the cube root of the Cy3 fluorescence intensity, $y = \sqrt[3]{I_{\mathrm{Cy3}}}$, where $I_{\mathrm{Cy3}}$ denotes the measured Cy3 fluorescence intensity for each particle. For a volumetric fluorescent label, the fluorescence signal is expected to scale approximately with the labelled particle volume and therefore with the cube of particle diameter, $I \propto d^3$. Taking the cube root of the fluorescence intensity consequently yields a quantity approximately proportional to particle diameter, $\sqrt[3]{I} \propto d$. Previous size-photometry measurements of fluorescently labelled extracellular vesicles[18] experimentally demonstrated this relationship for intraluminal staining, showing that volumetric fluorescence intensity scales with particle size as $d^3$. We therefore used $\sqrt[3]{I_{\mathrm{Cy3}}}$ as a size-related proxy rather than an absolute diameter measurement, because the fluorescence intensity was not independently calibrated to particle diameter.

## Nanoparticle data preprocessing and dataset construction

Raw microscopy data consisted of spatially corresponding iSCAT images acquired at 440, 555, and 740 nm together with a Cy3 fluorescence image for each FOV. The preprocessing pipeline operated on these four image channels jointly so that every detected particle could be represented by wavelength-matched iSCAT observations and a corresponding fluorescence-based target. Particle locations were identified from the Cy3 fluorescence channel. Each Cy3 image was first smoothed using a Gaussian filter with $\sigma = 1$ pixel to suppress high-frequency pixel noise. Candidate particle centers were then identified as local fluorescence maxima.

For each detected particle center, a $64 \times 64$-pixel image patch was extracted at the same spatial coordinates from the 440, 555, and 740 nm iSCAT images and from the Cy3 fluorescence image. The identical localization coordinates were therefore used across all four channels, preserving particle-level correspondence between wavelengths. Particles located near image boundaries were retained using padded patch extraction rather than discarded. The resulting particle-level dataset contained 183,654 particles. Particle-level fluorescence intensity was represented by the Cy3 signal at the detected particle location.

The complete particle dataset was randomly divided into training, validation, and test sets using a 70:15:15 split. A fixed random seed was used, and the split was performed in two stages using shuffled particle indices. This produced 128,557 training particles, 27,548 validation particles, and 27,549 test particles.

Intensity normalization was performed only after the train/validation/test split had been established. A single standard scaler was fitted using all pixel values from all three iSCAT wavelengths in the training set. Thus, the 440, 555, and 740 nm channels shared a common training-derived mean and standard deviation rather than being normalized independently. The fitted scaler had a mean of approximately 0.9680 and a standard deviation of approximately 0.1754. The same transformation was then applied without refitting to the training, validation, and test images, preventing information from the validation or test sets from influencing normalization.

The processed data structure supported all model configurations from the same underlying particle dataset. Single-wavelength models selected one of the registered iSCAT channels, corresponding to 440, 555, or 740 nm. The Fusion model received the three registered wavelength patches stacked as a three-channel input. The CrossWave student models used the selected reduced-wavelength channel while retaining the same particle identities and target values.

To mitigate the strong imbalance in the cube-root Cy3 intensity distribution during model training, a soft intensity-balanced sampling strategy was implemented. Training targets were divided into equally spaced intensity bins, and the sampling weight for particle $i$ was defined as $w_i \propto n_{b(i)}^{-\alpha}$, where $n_{b(i)}$ is the number of training particles in the intensity bin containing particle $i$, and $\alpha$ controls the strength of balancing. With $\alpha = 0$, sampling follows the original empirical distribution, whereas $\alpha = 1$ corresponds to strict inverse-frequency balancing. Sampling was implemented using weighted sampling with replacement and $\alpha = 0.3$.

## Model training and hyperparameter tuning of baseline and CrossWave models

Four CNN regression models were established as baselines for nanoparticle size-proxy prediction. Three single-wavelength models independently received particle images acquired at 440, 555, or 740 nm, whereas the multi-wavelength Fusion model received the spatially registered 440, 555, and 740 nm observations as a three-channel input. All models were trained to predict the cube-root-transformed Cy3 fluorescence intensity, $y = \sqrt[3]{I_{\mathrm{Cy3}}}$, and the same training, validation, and test partitions were used across wavelength configurations to enable direct comparison. Hyperparameter optimization was performed separately for the 440, 555, 740 nm, and Fusion input configurations using Optuna. The complete search space, fixed settings, and optimization criteria are summarized in Table 1.

CrossWave student models were subsequently trained under supervision from the optimized Fusion model, which served as the fixed teacher. Prediction- and feature-level distillation penalties were both weighted by 0.3, and the student models were optimized using the same hyperparameter search settings summarized in Table 1.

**Table 1 | Baseline CNN hyperparameter optimization setting for the 440, 555, 740 nm, and Fusion baseline CNN configurations.**

| Parameter | Type | Setting / search range |
| --- | --- | --- |
| Number of convolutional layers | Optimized | 4-6 |
| Initial convolutional channels | Optimized | 16, 24, 32, 48, or 64 |
| Channel multiplier | Optimized | 1.5 or 2 |
| Maximum convolutional channels | Fixed | 256 |
| Dense-layer width | Optimized | 96, 112, 128, 144, 160, 176, or 192 |
| Learning rate | Optimized | 1e-5 to 1e-3 (log-uniform) |
| Convolution kernel size | Fixed | 5 × 5 |
| Dense-layer depth | Fixed | 1 |
| Batch normalization | Fixed | Enabled |
| Pooling | Fixed | Enabled |
| Dropout | Fixed | 0 |
| Batch size | Fixed | 128 |
| Weight decay | Fixed | 1e-8 |
| Optimizer | Fixed | Adam |
| Loss function | Fixed | Mean squared error (MSE) |
| Maximum epochs per trial | Fixed | 150 |
| Early-stopping patience | Fixed | 20 epochs |
| Random seed | Fixed | 42 |
| Optuna trials per configuration | Fixed | 50 |
| Optimization objective | Selection criterion | Maximize validation $R^2$ |

## CrossWave framework and distillation objective

CrossWave transfers information from a richer multi-wavelength teacher to a reduced-wavelength student during training. Let $x^T$ denote the multi-wavelength observation available to the teacher and $x^S$ the reduced-wavelength observation available to the student. The teacher and student produce predictions

$$\hat{y}^T = f_T(x^T),\ \hat{y}^S = f_S(x^S), \tag{2}$$

and intermediate representations

$$E^T = g_T(x^T),\ E^S = g_S(x^S), \tag{3}$$

where $f_T$ and $f_S$ denote the teacher and student models and $g_T$ and $g_S$ denote the corresponding feature extractors at the selected distillation layer. The teacher model is pretrained using the richer wavelength configuration, and its parameters are fixed during student training.

The student is optimized using a weighted combination of task supervision, prediction distillation, and feature distillation:

$$\mathcal{L}_{\text{total}} = \alpha_t \mathcal{L}_{\text{sup}} + \alpha_p \mathcal{L}_{\text{pred}} + \alpha_f \mathcal{L}_{\text{feat}}, \tag{4}$$

where $\alpha_t$, $\alpha_p$, and $\alpha_f$ control the relative contributions of the three loss terms. The supervised loss constrains the student using the ground-truth target,

$$\mathcal{L}_{\text{sup}} = \ell(\hat{y}^S, y), \tag{5}$$

where $\ell$ denotes the task-specific supervised objective.

Prediction distillation encourages the student output to retain information captured by the richer teacher observation and is defined generally as

$$\mathcal{L}_{\text{pred}} = d_p(\hat{Y}^T, \hat{Y}^S), \tag{6}$$

where $d_p(\cdot,\cdot)$ is a discrepancy measure in prediction space. Feature distillation similarly aligns the internal representations of the teacher and student,

$$\mathcal{L}_{\text{feat}} = d_f(E^T, E^S), \tag{7}$$

where $d_f(\cdot,\cdot)$ measures discrepancy in representation space. The functions $d_p$ and $d_f$ are not restricted to a specific metric and can be selected according to the task and the availability of sample correspondence.

When teacher and student observations correspond to the same physical specimen or image, distillation can be performed using paired samples. For $N$ paired observations, feature distillation can be written as

$$\mathcal{L}_{\text{feat}}^{\text{paired}} = \frac{1}{N}\sum_{i=1}^{N} d_f\left(E_i^T, E_i^S\right), \tag{8}$$

with an analogous formulation for prediction distillation,

$$\mathcal{L}_{\text{pred}}^{\text{paired}} = \frac{1}{N}\sum_{i=1}^{N} d_p\left(\hat{y}_i^T, \hat{y}_i^S\right). \tag{9}$$

Here, $d_p$ and $d_f$ may be implemented using sample-wise measures such as MSE, Euclidean distance, cosine distance, or other similarity functions appropriate to the prediction and feature spaces.

CrossWave can also accommodate settings in which exact teacher-student correspondence is unavailable. In this case, distillation can be defined at the distribution level. Given teacher and student representation sets

$$\mathcal{E}^T = \left\{E_i^T\right\}_{i=1}^{N_T}, \; \mathcal{E}^S = \left\{E_j^S\right\}_{j=1}^{N_S}, \tag{10}$$

the feature-distillation objective can be written as

$$\mathcal{L}_{\text{feat}}^{\text{unpaired}} = d_f(\mathcal{E}^T, \mathcal{E}^S), \tag{11}$$

where $d_f$ measures the discrepancy between the teacher and student representation distributions ($\mathcal{E}^T$ and $\mathcal{E}^S$) rather than between individual paired samples. The same formulation can be applied to prediction distributions ($\hat{\mathcal{Y}}^T$ and $\hat{\mathcal{Y}}^S$),

$$\mathcal{L}_{\text{pred}}^{\text{unpaired}} = d_p\left(\hat{\mathcal{Y}}^T, \hat{\mathcal{Y}}^S\right). \tag{12}$$

Distribution-level discrepancy measures can therefore be used when only population-level correspondence is available. This formulation allows CrossWave to support both paired and unpaired knowledge transfer while separating the general framework from the specific discrepancy functions used in each application.

In the nanoparticle size-photometry case study, both prediction and feature distillation were implemented using MSE. This choice is consistent with the continuous regression setting and the availability of directly paired teacher-student observations for the same nanoparticles. MSE provides a simple sample-wise discrepancy measure for aligning both scalar predictions and intermediate representations, while assigning greater penalty to larger teacher-student deviations.

In the breast-tissue virtual-staining case study, both distillation terms were instead implemented using mean absolute $L_1$ loss. Here, the teacher and student operate on spatially structured image data, and $L_1$ provides a robust discrepancy measure for aligning image-derived predictions and intermediate representations without disproportionately weighting a small number of large local deviations. The use of MSE in nanoparticle size photometry and $L_1$ loss in virtual staining illustrates that CrossWave does not require a fixed distillation metric. Rather, the discrepancy functions can be selected according to the structure of the prediction and representation spaces and the characteristics of the application. These two implementations therefore demonstrate the compatibility of the CrossWave framework with different distillation objectives, although they do not imply that performance is independent of the particular loss function selected.

## Size photometry evaluation metrics

Model performance for nanoparticle size-proxy prediction was evaluated using the coefficient of determination ($R^2$), MAE, and RMSE. For $N$ particles with ground-truth targets $y_i$ and predictions $\hat{y}_i$,

$$R^2 = 1 - \frac{\sum_{i=1}^{N}(y_i - \hat{y}_i)^2}{\sum_{i=1}^{N}(y_i - \bar{y})^2}, \tag{13}$$

$$\text{MAE} = \frac{1}{N}\sum_{i=1}^{N} | y_i - \hat{y}_i |, \tag{14}$$

and

$$\text{RMSE} = \sqrt{\frac{1}{N}\sum_{i=1}^{N} (y_i - \hat{y}_i)^2}. \tag{15}$$

Here, $y_i = \sqrt[3]{I_{\text{Cy3},i}}$ denotes the cube-root-transformed Cy3 fluorescence intensity used as the size-related target.

To assess the distribution of particle-level prediction errors, the absolute error for each particle was calculated as $e_i = | y_i - \hat{y}_i |$, and summarized using the empirical cumulative distribution function (ECDF),

$$F(e) = \frac{1}{N}\sum_{i=1}^{N} 1\,(e_i \leq e), \tag{16}$$

where $1(\cdot)$ is the indicator function. The ECDF describes the fraction of particles with absolute prediction error below a given threshold and was used to compare error distributions across models without assuming a parametric form.

Performance was also evaluated across the size-proxy range to determine whether model accuracy varied with particle size. Test particles were grouped according to their ground-truth cube-root Cy3 intensity into intervals of $< 5$, 5-15, 15-25, 25-35, and $> 35$. MAE was calculated separately within each interval. This analysis was used to compare the relative performance of individual wavelength configurations across different particle-size regimes.

To quantify how much of the performance advantage of multi-wavelength Fusion was recovered by CrossWave, an advantage recovery rate was calculated for each single-wavelength configuration. For metrics in which higher values indicate better performance, such as $R^2$, the recovery rate was defined as

$$\text{Recovery} = \frac{R_{\text{CrossWave}} - R_{\text{baseline}}}{R_{\text{Fusion}} - R_{\text{baseline}}} \times 100\%. \tag{17}$$

where $R$ denotes the performance metric. For error metrics in which lower values indicate better performance, such as MAE and RMSE, the recovery rate was defined as

$$\text{Recovery} = \frac{R_{\text{baseline}} - R_{\text{CrossWave}}}{R_{\text{baseline}} - R_{\text{Fusion}}} \times 100\%. \tag{18}$$

A recovery rate of 100% indicates that CrossWave fully recovers the performance improvement achieved by the multi-wavelength Fusion model over the corresponding single-wavelength baseline.

## Representation analysis

To examine how knowledge distillation altered the internal representation learned by the reduced-wavelength models, latent embeddings were extracted from the selected feature layer of the pretrained Fusion teacher, the single-wavelength baseline models, and the corresponding CrossWave students. Embeddings were computed for the same held-out test particles used for performance evaluation, with model parameters fixed during feature extraction.

PCA was applied to the extracted embeddings to visualize the dominant structure of the learned representation in a two-dimensional space. Before PCA, embeddings were standardized across samples. The first two principal components were used for visualization, and particles were annotated according to their ground-truth size-proxy values to assess whether the latent space exhibited an ordered progression with particle size.

Representational similarity between each single-wavelength model and the multi-wavelength Fusion teacher was quantified using linear CKA. For teacher and student embedding matrices $X \in \mathbb{R}^{N \times d_T}$ and $Y \in \mathbb{R}^{N \times d_S}$, linear CKA was computed as

$$\mathrm{CKA}(X, Y) = \frac{\| X^\top Y \|_F^2}{\| X^\top X \|_F \| Y^\top Y \|_F}, \tag{19}$$

after centering the feature matrices across samples. CKA values range from 0 to 1, with larger values indicating greater similarity in the geometry of the learned representations. Linear CKA was calculated separately for the 440, 555, and 740 nm baseline models and their corresponding CrossWave students relative to the Fusion teacher.

Uncertainty in CKA was estimated using nonparametric bootstrap resampling of test particles. In each bootstrap iteration, particles were sampled with replacement from the held-out test set, the corresponding teacher and student embeddings were selected, and linear CKA was recomputed. The bootstrap distribution was used to estimate the mean representational similarity and its 95% confidence interval. The same bootstrap procedure was applied consistently across baseline and CrossWave comparisons to assess whether distillation increased alignment with the Fusion representation.

## Grad-CAM analysis

Grad-CAM was used to examine the spatial regions contributing to the nanoparticle size-proxy predictions of the single-wavelength baseline and CrossWave models. Grad-CAM maps were generated from the first convolutional layer of each model so that the visualization retained relatively fine spatial information from the input particle images.

For a given input image, gradients of the scalar regression output with respect to the selected convolutional feature maps were used to compute the channel-wise importance weights. The weighted feature maps were combined and passed through a rectified linear unit to obtain the Grad-CAM activation map. Each activation map was subsequently normalized to the range $[0, 1]$ for visualization, allowing spatial activation patterns to be compared across models and wavelength configurations.

Representative test particles were selected from low, intermediate, and high cube-root Cy3 intensity ranges, corresponding to different regions of the particle size-proxy distribution. The same particle examples were used across the baseline and CrossWave comparisons wherever applicable, allowing differences in spatial attention to be assessed directly for matched observations. Grad-CAM was used as a qualitative interpretability analysis and was not included in model training or quantitative performance evaluation.

## Breast-tissue autofluorescence and H&E dataset

The breast-tissue virtual-staining experiments were based on the MAF breast cancer dataset introduced by Sun et al.[5] The original study acquired unstained breast-tissue sections using a Pannoramic MIDI fluorescence slide scanner equipped with a 20× Plan-Apochromat objective. Three autofluorescence channels were collected: DAPI with 377/50 nm excitation and 477/60 nm emission, SpGr with 494/20 nm excitation and 527/20 nm emission, and SpOr with 543/22 nm excitation and 586/20 nm emission. Flat-field correction was enabled during acquisition.

For the corresponding H&E images, the same tissue sections were first imaged in the unstained state to acquire MAF signals and were subsequently deparaffinized, rehydrated, and stained using a standard H&E protocol. This sequential acquisition provided MAF and conventional H&E observations from the same tissue sections while preserving the unstained autofluorescence measurement before chemical staining.

For model development, the source dataset was processed into $256 \times 256$-pixel patches following tissue segmentation and background filtering. The original study used unpaired 19,989 MAF patches and 22,778 H&E patches for model development, with 10% reserved for validation and the remainder used for training. Consistent with the unpaired E-CycleGAN formulation, MAF and H&E patches were sampled as separate image domains during training, and exact pixel-level correspondence between individual MAF and H&E patches was therefore not required.

For the CrossWave experiments, the multispectral teacher and reduced-sensing student were trained using spatially corresponding spectral observations from the same MAF patch. The teacher received the richer MAF representation, whereas the student received only the DAPI channel from that same tissue location. This preserved the correspondence for feature- and prediction-level distillation while retaining the unpaired MAF-H&E training strategy of E-CycleGAN.

A separate set of 36 spatially corresponding MAF-H&E regions of interest was retained for held-out evaluation. For distribution-level evaluation, these images were divided into non-overlapping $256 \times 256$-pixel patches, yielding 14,850 MAF patches and 14,850 H&E patches. These paired images were not used for model development and enabled direct comparison between generated virtual H&E and the corresponding chemically stained H&E from the same tissue regions. The same held-out evaluation set was used for the DAPI-only baseline, the CrossWave student, and the multispectral teacher to support direct comparison of virtual-staining performance and morphological fidelity.

## E-CycleGAN baseline and CrossWave adaptation

The virtual-staining baseline was based on the E-CycleGAN architecture proposed for translation between MAF and H&E image domains. The model contains two reciprocal generators, $G_{\text{AF}\rightarrow\text{H\&E}}$ and $G_{\text{H\&E}\rightarrow\text{AF}}$, together with two PatchGAN discriminators. Each generator follows an encoder-decoder architecture with two downsampling stages, nine residual blocks, and two upsampling stages. The original E-CycleGAN objective combines adversarial and cycle-consistency losses with global feature-consistency and saliency-consistency constraints to preserve tissue structure during unpaired image translation.

For CrossWave, the pretrained MAF E-CycleGAN was used as the teacher, and its parameters were fixed during student training. The teacher received the full three-channel MAF input composed of DAPI, SpGr, and SpOr, whereas the student E-CycleGAN received only the DAPI channel. The student retained the same bidirectional E-CycleGAN structure and task-specific virtual-staining objectives as the baseline model, but was additionally optimized using prediction- and feature-level distillation from the multispectral teacher. This design allowed the student to learn from information available in the omitted SpGr and SpOr channels during training while requiring only DAPI at inference.

The CrossWave student objective was written as

$$\mathcal{L}_{\text{CrossWave}} = \mathcal{L}_{\text{E-CycleGAN}} + \alpha_p \mathcal{L}_{\text{pred}} + \alpha_f \mathcal{L}_{\text{feat}}, \tag{20}$$

where $\mathcal{L}_{\text{E-CycleGAN}}$ denotes the original virtual-staining objective and $\alpha_p$ and $\alpha_f$ control the contributions of prediction and feature distillation, respectively. The E-CycleGAN component comprises the bidirectional adversarial losses, cycle-consistency loss, global feature-consistency loss, and saliency-consistency loss described in the original implementation.

Prediction distillation constrained the DAPI-only student output toward the corresponding output of the multispectral teacher,

$$\mathcal{L}_{\text{pred}} = d_p\left(\hat{Y}^{T}_{\text{H\&E}}, \hat{Y}^{S}_{\text{H\&E}}\right), \tag{21}$$

where $\hat{Y}^{T}_{\text{H\&E}}$ and $\hat{Y}^{S}_{\text{H\&E}}$ denote the teacher and student virtual H&E outputs. Feature distillation was applied to selected internal generator representations,

$$\mathcal{L}_{\text{feat}} = d_f(E^T, E^S), \tag{22}$$

where $E^T$ and $E^S$ are the corresponding teacher and student feature representations. Because the teacher and student receive spectrally different observations of the same tissue region, the distillation terms transfer multi-wavelength information into the CrossWave DAPI model without requiring reconstruction of the omitted autofluorescence channels.

All models, including the MAF teacher, CrossWave DAPI, and the DAPI-only baseline, were trained for up to 100 epochs using Adam with $\beta_1 = 0.5$ and $\beta_2 = 0.999$, a batch size of 4, an initial generator learning rate of $2 \times 10^{-4}$, and an initial discriminator learning rate of $5 \times 10^{-5}$. Rather than using the fixed linear decay schedule of the original E-CycleGAN implementation, we adopted an adaptive learning-rate scheduler driven by validation FID. FID was evaluated after each epoch, and the learning rates of both the generator and discriminators were reduced by a factor of 0.5 when FID failed to improve by at least 0.5 for four consecutive epochs. The learning rates were bounded below at $1.25 \times 10^{-5}$ for the generators and $3.125 \times 10^{-6}$ for the discriminators. Early stopping was applied if FID did not improve for 12 consecutive epochs, and the checkpoint with the lowest validation FID was retained.

The student retained the original E-CycleGAN loss terms with penalty factors $\lambda_{\text{cyc}} = 10$, $\lambda_{\text{feat}} = 1$, and $\lambda_{\text{sal}} = 1$. CrossWave additionally applied prediction- and feature-level distillation with selected weights of $\alpha_p = 3$ and $\alpha_f = 1.5$, respectively. Both distillation terms used the $L_1$ distance. Prediction distillation aligned the student-generated virtual H&E image with the corresponding output of the frozen multispectral teacher, whereas feature distillation aligned the teacher and student representations after the generator residual stack. The teacher remained fixed throughout training, and only the CrossWave DAPI student was optimized.

### Virtual-staining evaluation

Virtual-staining performance was evaluated at both the image-distribution and morphology levels. Image-level similarity between generated virtual H&E images and real H&E images was quantified using FID and KID, with lower values indicating closer agreement between the generated and real-image distributions. For the CrossWave experiments, FID and KID were computed on the held-out evaluation set using the same evaluation pipeline for the DAPI-only baseline, CrossWave student, and multispectral teacher. KID was estimated using 50 subsets with up to 1,000 samples per subset. The same cached real-H&E feature representation was reused across model comparisons to ensure consistent reference statistics.

To assess whether CrossWave preserved diagnostically relevant tissue morphology, morphological features were extracted independently from the CrossWave-generated and ground-truth H&E images. Images were analyzed at 0.5× of the original spatial resolution. H&E optical-density channels were first obtained from RGB images by color decomposition. The hematoxylin channel was normalized using the $1^{\text{st}}$ and $99.5^{\text{th}}$ percentiles, smoothed with a $3 \times 3$ Gaussian filter, and thresholded using Otsu's method. Small foreground components were removed, and touching nuclei were separated using distance-transform-based watershed segmentation. Candidate nuclei were retained when their areas corresponded to 20-2,500 pixels at the original image resolution. Watershed seeds were identified from local distance maxima exceeding 12% of the maximum distance-transform value.

For each segmented nucleus, we measured maximum caliper, perimeter, area, eccentricity, circularity, and mean eosin optical density. Maximum caliper was derived from the larger dimension of the minimum-area bounding rectangle, while eccentricity was obtained by ellipse fitting. Nuclear circularity was calculated as

$$C = \frac{4\pi A}{P^2}, \tag{23}$$

where $A$ and $P$ denote contour area and perimeter, respectively. For the final circularity analysis, only the largest connected component of each watershed object was retained, and both area and perimeter were computed from the same contour to avoid inconsistencies caused by fragmented objects.

Cell-level features were estimated by assigning tissue pixels to the nearest segmented nucleus using a distance-transform-based approximation. Assignments were restricted to tissue regions and to a maximum radius of 18 pixels at the original resolution. Objects with estimated cell areas below 50 pixels were excluded. From the resulting cell regions, cell area, eccentricity, circularity, and nucleus-to-cell area ratio were calculated. Together with the six nuclear measurements, this yielded ten morphology-related features for comparison between CrossWave and real H&E images.

## Data availability

The dataset used in the iSCAT-based nanoparticle size-photometry case study has been deposited in Zenodo and is publicly available at https://doi.org/10.5281/zenodo.23547746. The breast-tissue multispectral autofluorescence dataset used in the virtual-staining case study was previously published and is publicly available through Zenodo at https://zenodo.org/records/17646116.

## Code availability

The source code for CrossWave is publicly available in two GitHub repositories. The particle-sizing implementation is available at https://github.com/JiaruiXie/CrossWave_ParticleSizing, and the virtual-staining implementation is available at https://github.com/JiaruiXie/CrossWave_VirtualStaining.

## Author contributions

Conceptualization: J.X. and A.W. Methodology: J.X. and A.W. Software: J.X. Validation: J.X. and A.W. Formal analysis: J.X. Investigation: J.X., A.W., L.A.H., M.S., Y.W., and N.G. Data curation: J.X., A.W., L.A.H., M.S., and N.G. Visualization: J.X. Resources: T.D., D.J., and Y.F.Z. Project administration: A.W. Supervision: T.D., D.J., and Y.F.Z. Funding acquisition: T.D., D.J., and Y.F.Z. Writing – original draft: J.X. Writing – review & editing: A.W., Y.W., D.J., and Y.F.Z. All authors reviewed and approved the final manuscript.

## Funding

This work was supported by McGill University’s DNA to RNA (D2R) initiative (grant no. RIM1-A3-004).

## Competing interests

The authors declare no competing interests.